\documentclass[10pt,twocolumn]{article}
\usepackage[margin=0.75in,columnsep=0.25in]{geometry}
\usepackage{mathptmx}
\usepackage{graphicx,booktabs,amsmath,xcolor,url,microtype,enumitem}
\usepackage[hidelinks]{hyperref}
\setlist{nosep,leftmargin=*}
\newcommand{\pizf}{$\pi_{0.5}$}
\title{\bfseries Feed the Hungriest Robot First, but Not All at Once:\\
\large De-synchronising Uploads for Robot Fleets Sharing Wi-Fi and an Edge GPU}
\author{Yichiet Aun\textsuperscript{1}, Fan Li\textsuperscript{2}, Shengbang Zhou\textsuperscript{2}, Soung-Yue Liew\textsuperscript{1}\\[2pt]
\small\textsuperscript{1}Faculty of Information and Communication Technology, Universiti Tunku Abdul Rahman (UTAR), Malaysia\\
\small\textsuperscript{2}Nanning Normal University, Nanning, Guangxi, China
}
\date{}

\begin{document}
\maketitle

\begin{abstract}
Robot fleets that share an edge GPU must coordinate observation uploads with batched inference and buffered action execution. GPU batching can align the depletion times of robot action buffers, causing the next observations to be uploaded together. On a shared Wi-Fi channel, these bursts create correlated transfer delays that a fixed per-robot network model does not capture. We investigate this interaction in an event-driven 802.11ax and TCP simulation parameterised by published L40S inference latencies and the observation payloads of open VLA serving software. With uncompressed observations, a just-in-time scheduler that assumes a fixed transfer delay has 57--98\% of its upload intervals overlapping another robot's and a p99 upload delay of about 57\,ms for eight GR00T robots, while the channel is busy only 21\% of the time. Its starvation for eight GR00T robots is 28.8\%, against 0.0\% for the same scheduler on an ideal network; it remains 19.8\% when the fixed estimate is replaced by the measured isolated transfer time, and 14.7\% when TCP restart after idle is disabled. We develop a channel-aware scheduler that combines slack-based robot selection, staggered observation uploads and model-dependent batch sizing. Over held-out seeds, it limits upload overlap to 0--13\%, records no starvation for eight GR00T robots, and delivers the chunk for 90\% of control steps within 133\,ms of observation capture, against 0\% for earliest-deadline-first and Lookahead scheduling with one upload per chunk. A comparison on an ideal network separates the gains due to channel-aware upload timing from those due to GPU-side scheduling, and the results identify configurations in which payload size or GPU capacity limits the benefit.
\end{abstract}

\section{Introduction}
Shared GPU inference allows multiple robots to execute computationally demanding vision-language-action (VLA) policies without a dedicated inference GPU on each robot~\cite{armory,kairos,rosa,robion,motionserve}. Each robot executes a buffered action chunk while the server computes a subsequent chunk. The serving system must therefore balance the efficiency of GPU batching against the time remaining before each robot exhausts its executable actions.

Recent systems address this problem through robot-aware request scheduling and execution management. Armory models action-buffer evolution and proposes Lookahead scheduling, using earliest-deadline-first (EDF) and round-robin policies as baselines~\cite{armory}. Other systems coordinate robot execution, model placement or inference stages~\cite{kairos,rosa,robion}. MotionServe jointly selects observation timing and GPU batch dispatch using execution slack~\cite{motionserve}. Selecting robots and forming batches by deadline or slack follows classic real-time scheduling~\cite{liu1973}; we treat it as a standard step. These approaches motivate a further question: how should observation uploads be coordinated when the robots also share a wireless channel?

A fixed transfer-delay estimate captures isolated communication cost but does not represent the dependence of one robot's transfer time on concurrent fleet traffic. This distinction matters when observations contain uncompressed images. The openpi-based configuration considered here sends approximately 300\,KB for two $224{\times}224$ RGB images, with larger payloads for additional cameras. When several robots upload together, their transfers compete for the same channel even if average channel utilisation is low.

GPU batching can create this concurrency. Robots receiving action chunks from the same batch may subsequently exhaust their buffers at similar times, particularly in a homogeneous fleet. A just-in-time scheduler that uses the same fixed network delay for these robots can then trigger simultaneous observation uploads. Shared-channel service delays the final arrivals, postpones the next GPU batch and causes action starvation. The resulting communication delay is coupled to the scheduler's previous decisions rather than independent of them.

We address this interaction by planning upload times together with the next GPU batch. The scheduler prioritises robots with limited remaining execution time, defers robots with sufficient buffer, and assigns separate observation-capture slots that are timed to precede GPU availability. It also selects a target batch size from the model's latency profile. This design targets continuous action availability and timely delivery within the same scheduling decision.

The paper makes three contributions. First, it characterises batch-induced upload synchronisation using a contention-aware wireless model, transport modelling and published VLA batch latencies, and quantifies how much of the effect depends on the transport's restart-after-idle behaviour. Second, it develops a scheduler that coordinates robot selection, upload timing and GPU batch size without requiring changes to the Wi-Fi protocol or access point. Third, it evaluates starvation, communication delay and action delivery under a stated delay criterion against EDF, Armory's Lookahead, a per-robot timer and two fixed-delay variants, across two models, three payload sizes, fleet sizes of 2--16 robots and transport variants, and uses an ideal-network comparison to separate network-timing effects from GPU-side scheduling effects. The evaluation also identifies configurations in which staggered uploads provide little benefit or incur a disadvantage.

In the simulation, we isolate the interaction between action buffers, shared-channel uploads and GPU batching. The resulting scheduling rules define the capture-control and batch-planning mechanisms for the planned edge-serving implementation. Physical-robot evaluation will assess whether the observed timing improvements translate into task-level benefits under variable wireless conditions.

\section{Batch-Induced Upload Synchronisation}\label{sec:intuition}
\begin{figure*}[t]\centering
\includegraphics[width=\textwidth]{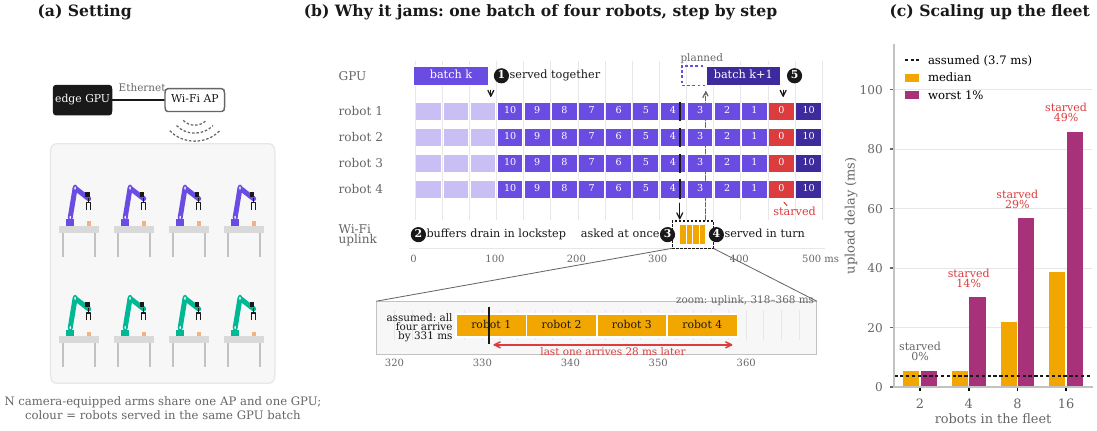}
\caption{Batch-induced upload synchronisation. (a)~Robots share a Wi-Fi access point and an edge GPU; colour identifies a common GPU batch. (b)~Four robots receive chunks together, deplete their buffers together and request observations simultaneously under a fixed-delay plan; upload service delays the next batch and produces starvation. Numbers indicate remaining actions on the 30\,Hz control grid; the zoom shows the uplink interval 318--368\,ms. Timing is illustrative, with GR00T latencies and 300\,KB observations. (c)~Median and p99 upload delay and starvation of the fixed-delay scheduler as the fleet grows (GR00T, 300\,KB, TCP, mean over seeds 4--8); the dashed line is the assumed 3.7\,ms delay.}\label{fig:concept}
\end{figure*}

Figure~\ref{fig:concept}(a) shows the system: camera-equipped robots share a Wi-Fi access point connected to an edge GPU. Figure~\ref{fig:concept}(b) illustrates how one GPU batch can synchronise subsequent uploads. Four robots receive action chunks together at approximately 95\,ms. Their buffers then decrease on the same 30\,Hz control-step grid, bringing the robots towards depletion together.

A just-in-time scheduler using a fixed 3.7\,ms transfer estimate requests all four observations at 327\,ms. The uploads compete for the shared channel and complete at different times. In the illustrated trace, the final observation arrives 28\,ms after the assumed arrival time. Because the next GPU batch waits for its observations, the batch starts late and the robots exhaust their buffers before the replacement chunks arrive.

Figure~\ref{fig:concept}(c) shows the corresponding scaling effect for GR00T with 300\,KB observations. As the fleet grows from two to sixteen robots, the median upload delay of the fixed-delay scheduler increases from 5.5 to 38.8\,ms, the p99 delay reaches approximately 86\,ms, and starvation increases from 0\% to 49\%, while the scheduler continues to assume a 3.7\,ms transfer delay. This example motivates modelling the timing of shared-channel demand in addition to average bandwidth.

\section{System Model}\label{sec:setting}
\subsection{Robot execution and action buffers}
Each robot runs a 30\,Hz control loop with control period $\Delta = 1/30$\,s. The inference model returns chunks of 20 actions. Following the execution horizons used in the reference serving configuration~\cite{armory}, fast robots execute at most $H = 10$ actions from each chunk, whereas slow robots execute at most 20. A new request requires at least five executed actions since the preceding request.

Execution and inference are asynchronous. A robot continues executing its current chunk while the server computes the next one and switches to the newest chunk on arrival. If no executable action remains, the robot is recorded as starved for that control step. Robots begin at uniformly sampled times within the first second, each with one full chunk. The evaluation considers fleets containing only fast robots and fleets in which half the robots are fast.

\subsection{GPU inference}
One edge GPU serves one model, with a maximum batch size of five in the main evaluation. We use the published L40S latency profiles of Armory~\cite{armory}, rounded to milliseconds in Table~\ref{tab:params}. The GR00T profile corresponds to the GR00T N1.7 measurements reported in that source. The latency of \pizf{} increases more strongly with batch size than that of GR00T, creating different trade-offs between batch efficiency and action delivery time.

\begin{table}[t]\centering\small
\caption{Main system parameters and GPU batch latencies (rounded from the published L40S profiles~\cite{armory}).}\label{tab:params}
\begin{tabular}{@{}ll@{}}\toprule
Parameter & Value\\\midrule
Control loop / chunk & 30\,Hz / 20 actions\\
Executed horizon & fast: $\le$10 actions; slow: $\le$20\\
Request eligibility & $\ge$5 newly executed actions\\
Observation / chunk payload & 25, 300 or 600\,KB / 1.2\,KB\\
Wireless & 802.11ax, 480\,Mbps, 80\,MHz, 1 SS, MCS\,9\\
Main batch cap & 5\\
\pizf{} latency, batch 1--5 & 73/110/142/178/211\,ms\\
GR00T N1.7 latency, batch 1--5 & 72/77/84/92/101\,ms\\\bottomrule
\end{tabular}
\end{table}

\subsection{Observation and action payloads}
The observation payloads represent an openpi-based serving configuration in which images are resized to $224 \times 224$ uint8 arrays and serialised with MessagePack over WebSocket, with compression disabled. Two RGB images occupy $2 \times 150{,}528$ bytes (decimal KB are used throughout; MessagePack and WebSocket framing add a small overhead that we fold into the rounded 300\,KB), and four images approximately 600\,KB. We also evaluate a 25\,KB JPEG payload to represent a compressed observation configuration. Returned action chunks contain approximately 1.2\,KB. These payload sizes are evaluated independently of any effect of compression on policy accuracy.

\subsection{Shared wireless channel}
A single 802.11ax access point serves all robots at a configured PHY rate of 480\,Mbps, using one spatial stream, an 80\,MHz channel and MCS\,9. Robots are stationary and have good link quality. Observation uploads, action returns, capture commands and transport acknowledgements share the channel, and the access point contends for access alongside the robot stations. The evaluation therefore captures contention among fleet transmissions under controlled link conditions.

\section{Characterising the Scheduling--Network Interaction}\label{sec:jam}
\subsection{Simulator and validation scope}
We implement event-driven EDCA best-effort channel access with 9\,$\mu$s slots, an arbitration inter-frame space of SIFS (16\,$\mu$s) plus three slots, and a contention window ranging from 15 to 1023 with binary exponential backoff and no retry limit. Stations collide when they select the same transmission slot. Each channel access aggregates queued bytes for one destination up to a maximum PPDU duration of 5.484\,ms, with a 40\,$\mu$s preamble and a BlockAck exchange (SIFS + 32\,$\mu$s); a collision occupies the longest colliding PPDU plus an acknowledgement timeout (SIFS + 32\,$\mu$s). Every new access draws a backoff; capture effects and PHY errors are not modelled.

\begin{figure}[t]\centering
\includegraphics[width=0.92\columnwidth]{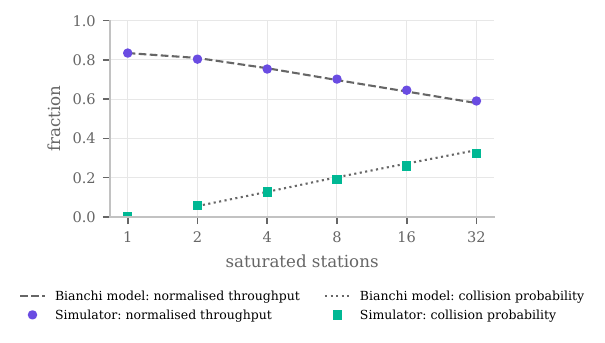}
\caption{Saturation comparison between the contention model and Bianchi's analysis~\cite{bianchi} for 1--32 stations: normalised throughput and conditional collision probability per transmission. The comparison assesses the contention component only.}\label{fig:bianchi}
\end{figure}

Figure~\ref{fig:bianchi} compares the contention model with Bianchi's analytical model~\cite{bianchi} (basic access, $W = 16$, $m = 6$ backoff stages, no retry limit) under saturation for 1--32 stations, each sending 60,000-byte payloads with the same overheads. The simulated normalised throughput (delivered payload bits divided by PHY rate and time) differs from the model by at most 1.8\% relative error, and the conditional collision probability per transmission by at most 1.7 percentage points (at most 6.2\% relative error). This check supports the contention component under saturation; it does not validate the complete 802.11ax behaviour, bursty TCP dynamics or the robot-serving workload, for which a burst-transfer measurement on a commodity access point or an independent packet-level simulator is still required.

\paragraph{Transport model.} The TCP model uses a 1,448-byte MSS with 52 bytes of headers per segment, an initial window of ten segments~\cite{rfc6928}, and window growth by the number of acknowledged segments (slow start; no congestion avoidance phase is reached in these transfers, and the window is capped at 4,000 segments). After a burst of $k$ segments is delivered, the receiver returns $\lceil k/2 \rceil$ cumulative acknowledgements of 70 bytes each as one transmission over the shared channel, and delivery is in order. When a connection has no data in flight or queued and has been idle for more than 0.2\,s, the next transfer restarts with window $\min(\text{cwnd}, \text{IW})$, following the restart rule of RFC~5681~\cite{rfc5681}; the 0.2\,s threshold represents the minimum retransmission timeout rather than a per-connection estimate. MAC retransmission of collided frames is modelled; residual losses requiring TCP recovery are excluded by assumption. The configuration represents selected behaviours of WebSocket- and gRPC-based serving over a Linux-like TCP stack, not every deployment of these protocols.

An isolated 300\,KB upload takes 7.6\,ms when it starts after an idle period and therefore begins with the restart window, and 5.5\,ms when the window is already open. Whether restart occurs depends on how often each robot uploads: it applies to about 2\% of uploads of the proposed scheduler for eight GR00T robots, which upload about every 140\,ms, and to 99\% for eight \pizf{} robots, which upload less often than every 0.2\,s because the GPU is saturated. Section~\ref{sec:sens} reports results with restart disabled.

A UDP-style variant marks a message complete when all its bytes have arrived and removes TCP-specific window and acknowledgement behaviour. It provides a transport sensitivity comparison relevant to datagram-based robot communication, rather than a full model of DDS middleware.

\subsection{Concurrent uploads under a fixed-delay scheduler}
\begin{figure}[t]\centering
\includegraphics[width=\columnwidth]{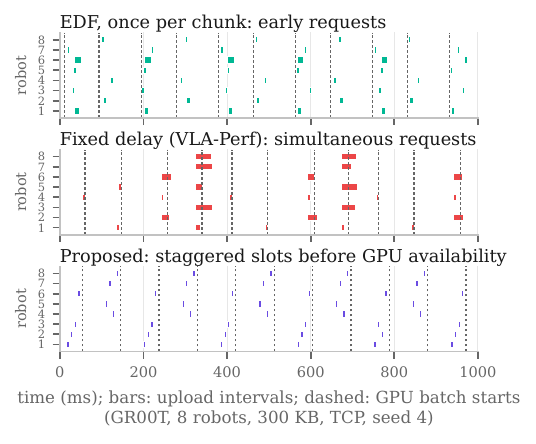}
\caption{Upload intervals over one second for eight GR00T robots with 300\,KB observations (TCP, seed 4). Dashed lines indicate GPU batch starts.}\label{fig:timeline}
\end{figure}

Figure~\ref{fig:timeline} shows one second of upload activity for eight GR00T robots with 300\,KB observations. The fixed-delay just-in-time scheduler requests all members of an upcoming batch together, producing groups of overlapping uploads. EDF with one upload per chunk requests observations earlier, whereas the channel-aware scheduler assigns consecutive upload slots before the next GPU batch.

The fixed-delay baseline estimates transfer time as 2.5\,ms plus payload size divided by 2\,Gbps, the Wi-Fi parameterisation of VLA-Perf~\cite{vlaperf}, which gives 3.7\,ms for 300\,KB. Apart from this estimate and the absence of staggering, it uses the same planner as the proposed scheduler (Section~\ref{sec:design}). Because this estimate is optimistic for the simulated link, we also evaluate a \emph{measured} fixed-delay variant that uses the same start-up measurement as the proposed scheduler (7.6\,ms plus a 15\% margin for 300\,KB over TCP) but still requests all batch members at once. The difference between the two variants isolates the effect of the optimistic estimate; the difference between the measured variant and the proposed scheduler isolates the effect of simultaneous requests.

\begin{figure*}[t]\centering
\includegraphics[width=\textwidth]{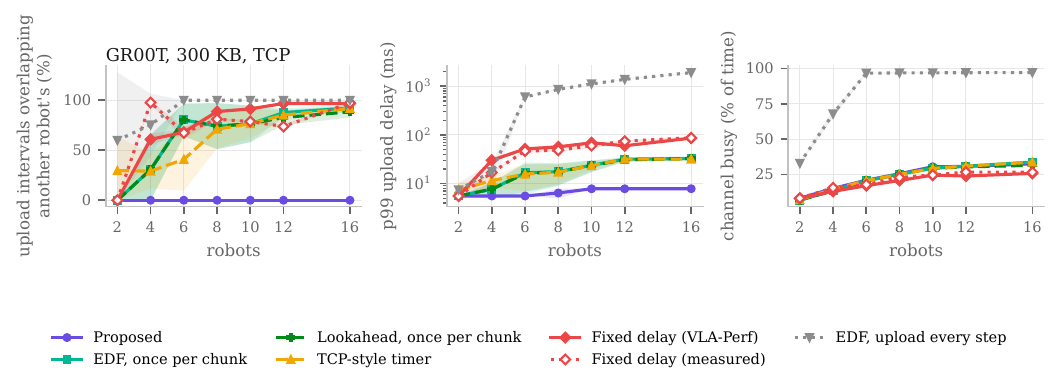}
\caption{Upload timing and channel use for GR00T with 300\,KB observations over TCP. Left: fraction of upload intervals (capture to last byte at the server) overlapping another robot's interval. Centre: p99 upload delay per run, averaged over seeds (log scale). Right: channel utilisation. Shaded bands: 95\% intervals over seeds 4--8.}\label{fig:jam}
\end{figure*}

Figure~\ref{fig:jam} quantifies upload overlap, tail delay and channel utilisation for GR00T at 300\,KB. Across the uncompressed-payload configurations with four or more robots, 57--98\% of the upload intervals of the fixed-delay scheduler overlap another robot's interval. For eight GR00T robots its p99 upload delay is approximately 57\,ms, compared with 7.6\,ms for an isolated upload. Collisions account for about 5\% of transmissions, indicating that queued service within upload bursts, rather than collision frequency, accounts for most of the delay. For this configuration, channel utilisation stays at or below 26\%, so a low average load does not imply that transfers meet their scheduled arrival times.

For eight GR00T robots, the starvation of the fixed-delay scheduler is 0.0\% on the ideal network and 28.8\% on shared Wi-Fi; with the measured estimate it is 19.8\%. For eight \pizf{} robots the corresponding values are 26.3\%, 46.9\% and 43.5\%. The network timing assumption therefore materially affects action availability in addition to the GPU capacity constraint, and most of the effect persists when the transfer estimate is calibrated to the simulated link.

\subsection{Early requests and observation age}
EDF with one upload per chunk also produces overlapping uploads (11--98\%), but its earlier requests provide more time to absorb transfer delays. At 300\,KB, its starvation on Wi-Fi equals that on the ideal network at every fleet size. Observations, however, wait before inference: with eight robots, their median age at inference start is 150\,ms for \pizf{} and 74\,ms for GR00T. Armory's Lookahead with one upload per chunk and the per-robot round-trip-time timer show the same trade-off.

Uploading at every control step increases traffic further. In the push-every-step EDF and Lookahead configurations, the channel saturates from six robots at 300\,KB and starvation reaches 78--92\%. Together, these results motivate coordinating observation timing with both channel service and GPU availability: early capture provides transfer slack but increases observation age, while simultaneous just-in-time capture leaves insufficient transfer slack.

\section{Channel-Aware Scheduler}\label{sec:design}
\subsection{Robot selection}
The server maintains an estimate of each robot's remaining executable action-buffer time, $T_j$, using the buffer-mirroring approach of prior serving systems~\cite{armory}. When a GPU batch starts at time $t$, the scheduler plans the next batch for the expected completion time $t_\text{end}$ of the current batch. For each robot without an outstanding request, it estimates the slack remaining after service in the next batch,
\[
s_j = (t + T_j) - (t_\text{end} + L(b_\text{max}) + \delta),
\]
where $L(b)$ is the inference latency for batch size $b$, $b_\text{max}$ is the batch cap and $\delta = 5$\,ms is the allowance for returning the action chunk. Using $L(b_\text{max})$ makes the estimate conservative relative to smaller batches.

Robots with slack above $2L(b_\text{max})$ are deferred, following the defer-and-promote principle of MFS~\cite{nuska}: requests with sufficient remaining time need not consume service immediately. Among the remaining candidates, robots whose deadlines remain feasible are ordered by increasing slack (ties by robot index) before robots already predicted to miss their deadlines. Observations that have arrived but have not yet been served are included first. A robot with an outstanding request is not selected again, which prevents duplicate requests.

\subsection{Staggered capture and upload slots}
The scheduler measures the isolated upload duration at start-up and adds a 15\% margin to obtain the slot duration $\tau$. For $k$ selected robots that still need to upload, in the selection order above, capture times are
\[
c_i = \max\!\big(t,\; t_\text{end} - g - k\tau\big) + i\tau, \qquad i = 0, \dots, k-1,
\]
with guard interval $g = 2$\,ms. When $t_\text{end} - g - k\tau \ge t$, the uploads occupy consecutive slots and, under the nominal slot duration, the final upload completes $g$ before the GPU becomes available. Otherwise the slots start immediately and the last one ends after $t_\text{end}$; the batch is then delayed by the dispatch rule below rather than reduced. The most urgent robot receives the earliest slot, which gives it the largest transfer margin at the cost of a slightly older observation.

These are application-level transmission plans. Separate capture times reduce intentionally concurrent uploads, but do not reserve the wireless medium or guarantee that a transfer finishes within its slot. In the simulation, each 120-byte capture command carries an absolute capture time and the robot captures at the later of that time and command arrival, which assumes that robot and server clocks agree. A deployment can avoid clock synchronisation by sending each command with a relative delay, $c_i$ minus the send time, which the robot applies on receipt; the capture error then equals the variation of the command's one-way delay. Measuring this delay and its variation on real hardware is part of the planned implementation.

\subsection{Model-dependent batch sizing}
Larger batches amortise GPU work across robots but increase the delay before new action chunks arrive. The scheduler selects a target batch size using an estimate of executable actions delivered per unit of GPU time,
\[
b^\ast = \arg\max_{1 \le b \le b_\text{max}} \frac{b \cdot \max\!\big(0,\, \bar H - (L(b) + \tau + \delta)/\Delta\big)}{L(b)},
\]
where $\bar H$ is the mean usable chunk length of the active robots. With the evaluated profiles and all-fast fleets, $b^\ast = 2$ for \pizf{} and $b^\ast = 5$ for GR00T. This selection is a scheduling heuristic rather than a proof of a globally optimal batch size.

\subsection{Late admission and dispatch}
After the plan is formed, another robot may become urgent. If its slack falls below $2L(b_\text{max})$ and the plan contains fewer than $b^\ast$ members, the scheduler admits it when an additional slot fits immediately before the earliest planned slot and starts at least 2\,ms in the future. Late admission does not alter the dispatch timeout.

The next batch starts as soon as the GPU is free and all planned observations have arrived. Otherwise it starts at $t_\text{end} + 10$\,ms with the observations available at that time. If none is available at expiry, no batch is formed and a new plan is computed immediately. Planned members whose observations arrive after dispatch keep their outstanding request; their observations are held and placed first in the next plan. The design coordinates capture timing and batch formation over either transport variant without requiring access-point modifications. MAC-level enforcement through scheduled uplink access, and slot durations that adapt to observed lateness, are possible extensions.

\section{Evaluation}\label{sec:eval}
\subsection{Experimental design and comparison scope}
Each run covers 60\,s, with the first 5\,s excluded from measurement. The scheduler was developed and tuned on seeds 1--3; all reported results use seeds 4--8, which were not used during development. A seed fixes the robots' start times and the channel's random backoff draws, and all schedulers in a configuration use the same five seeds, which allows paired comparisons. Values are means over the five seeds; shaded bands and $\pm$ values are 95\% $t$-intervals over seeds (paired differences where stated).

The main grid covers fleets of 2, 4, 6, 8, 10, 12 and 16 robots, three payloads and two models over TCP with all-fast fleets: 9 schedulers $\times$ 210 configurations, plus 350 ideal-network runs (5 schedulers at 300\,KB), giving 2,240 runs. Additional runs repeat the 9 schedulers with half-fast fleets, UDP-style transport and TCP restart disabled (1,890 runs each), run two ablations in all-fast and half-fast fleets (840 runs), and raise the batch cap to 8 and 10 with extrapolated latencies (600 runs), for 7,110 additional runs.

\begin{table}[t]\centering\small
\caption{Schedulers: upload trigger and batch formation. All use batch cap 5 in the main grid.}\label{tab:sched}
\setlength{\tabcolsep}{2.5pt}
\begin{tabular}{@{}p{2.25cm}p{2.6cm}p{2.9cm}@{}}\toprule
Scheduler & Upload trigger & Batch formation\\\midrule
EDF, every step & every control step & 5 earliest deadlines$^a$\\
EDF, once per chunk & $\ge$5 new actions & 5 earliest deadlines\\
EDF + $b^\ast$ & $\ge$5 new actions & $b^\ast$ earliest deadlines\\
Lookahead (push / chunk) & as EDF variants & max.\ added robot time per GPU second, $L{=}1$, $w{=}1$\\
TCP-style timer & buffer $\le$ srtt$+$4rttvar$+\Delta$ & 5 earliest deadlines\\
Fixed delay (VLA-Perf / measured) & server command, all at once & proposed selection, $b^\ast$ target\\
Proposed & server command, staggered slots & slack order, $b^\ast$ target\\\bottomrule
\end{tabular}\\[2pt]
{\footnotesize $^a$Only observations with $\ge$5 new actions since the last served one are eligible.}
\end{table}

\paragraph{Baselines.} Table~\ref{tab:sched} summarises the schedulers. EDF dispatches, whenever the GPU is free, the ready observations of the robots whose queued actions run out first~\cite{armory}. EDF + $b^\ast$ applies the proposed batch-size rule to EDF, separating the effect of batch size from that of request timing. Lookahead is a scheduler-level implementation of Armory's one-step Lookahead~\cite{armory} ($L = 1$, all weights $w_j = 1$) in the same simulator: when the GPU becomes free, it scores each candidate batch by the robot execution time it adds within a 1\,s window, simulated from the server's buffer mirror with the batch latency and a 2\,ms chunk-return estimate, divided by the batch latency, and dispatches the best batch. With unit weights the score of a batch of a given size is a sum of per-robot gains, so the best batch of each size consists of the robots with the largest gains, and the search over sizes 1--5 is exact. The paper's prose and pseudocode describe the score slightly differently~\cite{armory}; we use the marginal gain within the 1\,s window per GPU second, and we do not reproduce Armory's serving infrastructure. The TCP-style timer estimates each robot's request round-trip time with the RFC~6298 estimator~\cite{rfc6298}. The two fixed-delay variants are described in Section~\ref{sec:jam}; they are not reimplementations of MotionServe or another complete system. We also run the proposed scheduler, the fixed-delay scheduler, EDF, Lookahead and the timer on an ideal network, in which every transfer takes 0.2\,ms; this is a reference configuration, not a bound for all policies.

\subsection{Metrics}
\emph{Starvation} is the fraction of robot control steps after warm-up without an executable action, pooled over all robots of a run. \emph{Observation age at inference start} is the time from capture to the start of the GPU batch that uses the observation (median per run). \emph{Upload delay} is the time from capture, when the robot hands the observation to the transport, to the arrival of its last byte at the server; the median and p99 are computed per run over all uploads. \emph{Upload overlap} is the fraction of these upload intervals that overlap the interval of another robot; it refers to application-level transfer intervals, not simultaneous transmission on the channel, which the MAC serialises. All metrics are computed per run and then averaged over seeds.

We also report \emph{action delivery within a delay limit}: the fraction of control steps that execute an action from a chunk whose capture-to-arrival delay satisfies $t_a - t_c \le D\Delta$, where $t_c$ is the capture time of the observation and $t_a$ the arrival time of the chunk at the robot. Starved steps do not qualify. This metric combines action availability with the delay before a chunk reaches the robot; it does not measure the age of the observation at each later execution step, which we report separately as the median \emph{execution age} (execution time minus capture time over all executed actions), and it does not establish task success. We report $D = 0, \dots, 12$ and highlight $D = 4$ (133\,ms), a short-delay operating point within the range studied in prior asynchronous-execution work~\cite{rtc,vlash,agouzoul}. The complete curves avoid treating one threshold as a universal task-level tolerance; the tolerable delay depends on the policy, task and execution method.

\begin{figure*}[t]\centering
\includegraphics[width=\textwidth]{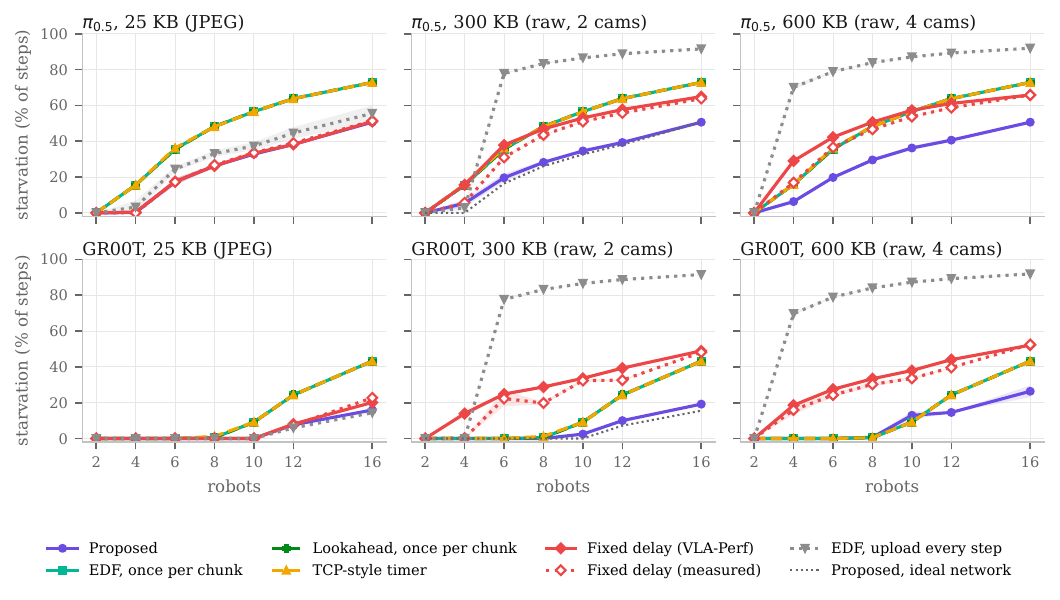}
\caption{Starvation across fleet size, model and observation payload for all-fast fleets over TCP (mean over seeds 4--8; bands: 95\% intervals). Lookahead with one upload per chunk coincides with EDF in all-fast fleets. The ideal-network curve uses the proposed scheduler.}\label{fig:starve}
\end{figure*}

\subsection{Starvation across fleet sizes}
Figure~\ref{fig:starve} reports starvation across models, payload sizes and fleet sizes. With uncompressed observations, the proposed scheduler remains within approximately 0--5 percentage points of its ideal-network reference. At 300\,KB with GR00T, no starvation is recorded up to eight robots in any of the five seeds. Starvation is 2.5\%, 10.0\% and 19.2\% at ten, twelve and sixteen robots, compared with 9.2\%, 24.3\% and 43.2\% for EDF once per chunk and for Lookahead, 39.3\% and 49.0\% at twelve and sixteen for the VLA-Perf fixed-delay variant, and 32.6\% and 48.1\% for the measured variant. The paired difference to the lowest-starvation baseline at twelve GR00T robots is $-14.3 \pm 0.1$ percentage points. In all-fast fleets, Lookahead selects the same batches as EDF in almost every case, as every robot's gain is dominated by the same depletion order.

The \pizf{} configurations are more strongly constrained by GPU service time. A fast robot requires approximately three chunks per second, while a batch of five takes 211\,ms, so starvation emerges from approximately six robots under every scheduler. With eight robots, the proposed scheduler records $28.2 \pm 1.0$\% starvation against 26.1\% on the ideal network and 48.3\% for EDF.

\subsection{Separating network timing from GPU-side scheduling}
Two comparisons separate the sources of these differences. First, on the ideal network the fixed-delay scheduler and the proposed scheduler perform almost identically (\pizf{}, eight robots: 26.3\% and 26.1\%; GR00T, twelve robots: 8.1\% and 7.2\%), because the two differ only in upload timing. Their gap on Wi-Fi (46.9\% versus 28.2\%, and 39.3\% versus 10.0\%) is therefore attributable to channel-aware upload timing. Second, EDF reaches the same starvation on the ideal network as on Wi-Fi (\pizf{}, eight robots: 48.3\%; GR00T, twelve robots: 24.3\%), so the proposed scheduler's advantage over EDF is largely a GPU-side scheduling effect of just-in-time planning, deferral and batch sizing, which is present even without contention. Giving EDF the same batch-size rule does not close this gap: EDF + $b^\ast$ starves more than EDF for \pizf{} (58.3\% versus 48.3\% at eight robots) and identically for GR00T, where $b^\ast$ equals the cap. The proposed scheduler's batch-size choice is therefore effective only in combination with just-in-time request planning; its network contribution is the staggering that makes just-in-time planning viable on a shared channel.

\begin{figure*}[t]\centering
\includegraphics[width=\textwidth]{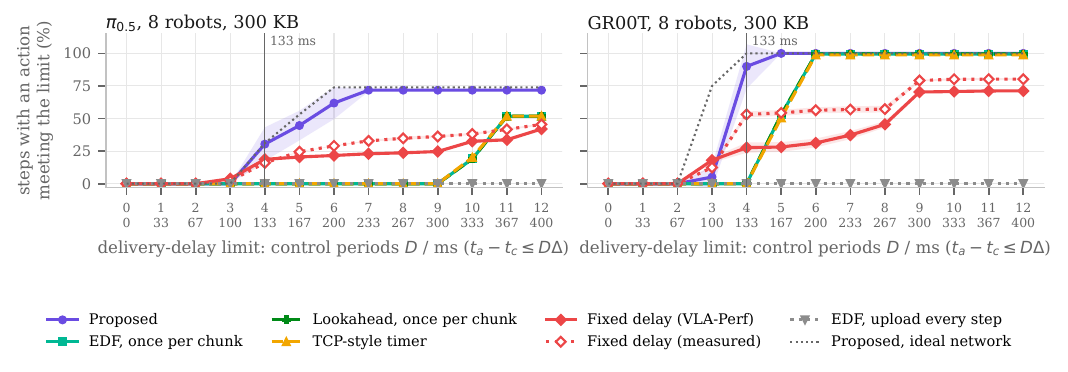}
\caption{Fraction of control steps executing an action whose chunk arrived within $D\Delta$ of observation capture ($t_a - t_c \le D\Delta$), eight robots, 300\,KB, TCP. The vertical line marks 133\,ms ($D = 4$). Bands: 95\% intervals over seeds.}\label{fig:freshcurve}
\end{figure*}

\begin{figure*}[t]\centering
\includegraphics[width=\textwidth]{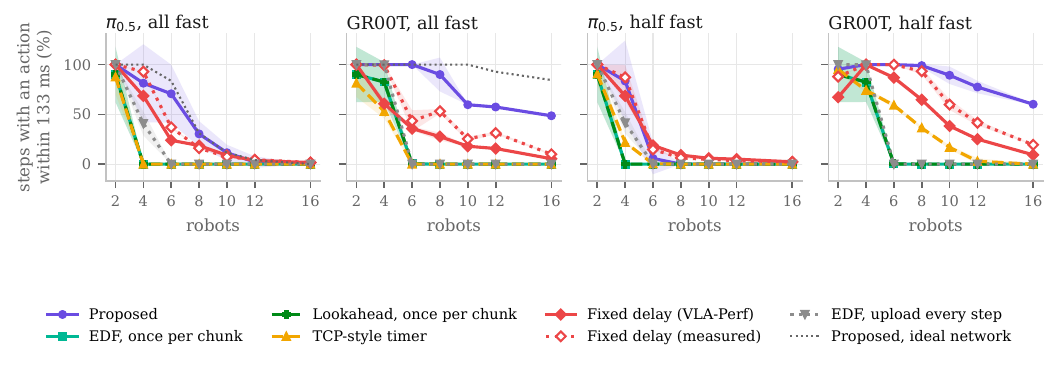}
\caption{Fraction of control steps executing an action delivered within 133\,ms of capture, across fleet sizes (300\,KB, TCP), for all-fast and half-fast fleets. Starved steps do not qualify.}\label{fig:freshn}
\end{figure*}

\subsection{Action delivery under delay limits}
Figure~\ref{fig:freshcurve} shows the fraction of qualifying control steps as the delay limit varies for eight robots and 300\,KB observations, and Figure~\ref{fig:freshn} extends the 133\,ms comparison across fleet sizes and compositions. For eight GR00T robots, $90 \pm 17$\% of control steps execute an action delivered within 133\,ms under the proposed scheduler, compared with 0\% for EDF once per chunk, Lookahead and the TCP-style timer, 28\% for the VLA-Perf fixed-delay variant and 53\% for the measured variant. At twelve GR00T robots the proposed scheduler retains 57\%, while no baseline exceeds 31\%. For GR00T, the EDF-type schedulers deliver their chunks 133--167\,ms after capture; they qualify for limits of five steps (167\,ms) and above (Figure~\ref{fig:freshcurve}).

For eight \pizf{} robots, 30\% of control steps qualify under the proposed scheduler, against 31\% under its ideal-network configuration, whereas EDF requires a limit of ten steps (333\,ms) before any of its actions qualify. Across the 300\,KB cases, the median observation age at inference start is 18--28\,ms for the proposed scheduler and 36--194\,ms for EDF, and the median execution age is 173--401\,ms and 200--500\,ms, respectively; execution age includes the GPU time and the time each action waits in the chunk. In half-fast \pizf{} fleets, the larger target batch selected for the longer mean horizon delays chunk delivery beyond 133\,ms for all schedulers. No evaluated method satisfies limits of $D \le 2$ (67\,ms) at eight robots, consistent with GPU inference alone requiring more than two control periods.

\begin{figure}[t]\centering
\includegraphics[width=\columnwidth]{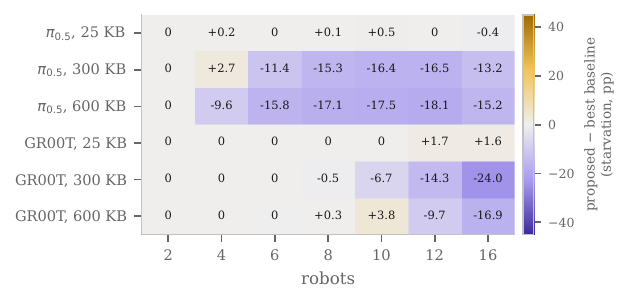}
\caption{Starvation of the proposed scheduler minus that of the lowest-starvation baseline in each configuration, in percentage points (all-fast, TCP; baselines include EDF, EDF + $b^\ast$, Lookahead, the timer and both fixed-delay variants). Negative values favour the proposed scheduler.}\label{fig:regime}
\end{figure}

\subsection{Operating regimes}
Figure~\ref{fig:regime} compares the proposed scheduler with the lowest-starvation baseline in each configuration. The largest reductions occur with uncompressed observations as the fleet grows; for \pizf{} the strongest baseline is then the measured fixed-delay variant, which shares the proposed planner. Several configurations instead favour a baseline. With 25\,KB observations and twelve to sixteen GR00T robots, push-every-step EDF has 1.6--1.7 percentage points less starvation (paired 95\% intervals $\pm 0.1$): small uploads create little contention and the server always holds a recent observation. With four \pizf{} robots at 300\,KB, push-every-step Lookahead is lower by $2.7 \pm 3.3$ points, a difference within seed variation. With ten GR00T robots at 600\,KB, Lookahead is lower by $3.8 \pm 2.3$ points: five upload slots of about 15\,ms occupy most of a 100\,ms GPU batch, leaving little flexibility for the upload plan. When communication is inexpensive, frequent observation updates may suffice; when the planned upload sequence occupies most of the available GPU interval, staggered timing has limited scheduling flexibility.

\begin{figure*}[t]\centering
\includegraphics[width=\textwidth]{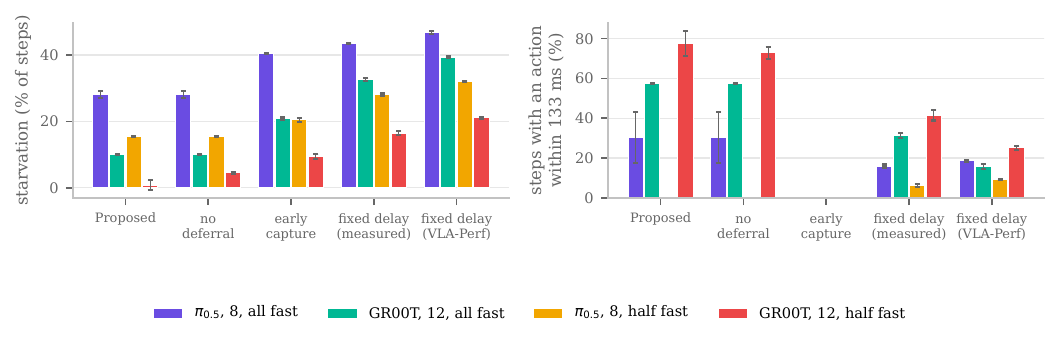}
\caption{Component analysis with 300\,KB observations, eight \pizf{} robots and twelve GR00T robots, all-fast and half-fast fleets. Variants remove deferral, capture as early as possible while retaining separate slots, or request all batch members at once with the measured or the VLA-Perf delay estimate. Error bars: 95\% intervals over seeds.}\label{fig:ablation}
\end{figure*}

\subsection{Component analysis}
Figure~\ref{fig:ablation} removes one component at a time. Requesting all batch members at once produces the largest degradation, with the measured estimate (GR00T, twelve robots: 32.6\% starvation) and more so with the VLA-Perf estimate (39.3\%), against 10.0\% for the proposed scheduler. Capturing early while retaining separate slots avoids synchronisation but raises starvation (GR00T, twelve robots: 20.8\%) and eliminates deliveries within 133\,ms, because observations then wait for the GPU. Deferral has little effect in homogeneous fast fleets but matters in mixed fleets: for half-fast GR00T fleets, removing it increases starvation from 0.8\% to 4.5\% at twelve robots and from 8.4\% to 14.5\% at sixteen.

\begin{table*}[t]\centering\small
\caption{Sensitivity to transport and fleet composition (300\,KB). Each entry: starvation (\%) / steps with an action delivered within 133\,ms (\%), mean over seeds 4--8. Lookahead and EDF upload once per chunk.}\label{tab:robust}
\setlength{\tabcolsep}{4pt}
\begin{tabular}{@{}llccccc@{}}\toprule
Transport / fleet & Model, robots & Proposed & EDF & Lookahead & Fixed (VLA-Perf) & Fixed (measured)\\\midrule
TCP & GR00T, 8 & 0.0\,/\,90 & 0.5\,/\,0 & 0.5\,/\,0 & 28.8\,/\,28 & 19.8\,/\,53\\
 & GR00T, 12 & 10.0\,/\,57 & 24.3\,/\,0 & 24.3\,/\,0 & 39.3\,/\,16 & 32.6\,/\,31\\
 & $\pi_{0.5}$, 8 & 28.2\,/\,30 & 48.3\,/\,0 & 48.3\,/\,0 & 46.9\,/\,19 & 43.5\,/\,16\\
\midrule
TCP, no restart & GR00T, 8 & 0.0\,/\,95 & 0.5\,/\,0 & 0.5\,/\,0 & 14.7\,/\,59 & 10.5\,/\,68\\
 & GR00T, 12 & 8.9\,/\,75 & 24.3\,/\,0 & 24.3\,/\,0 & 24.7\,/\,54 & 13.7\,/\,68\\
 & $\pi_{0.5}$, 8 & 27.6\,/\,31 & 48.3\,/\,0 & 48.3\,/\,0 & 36.4\,/\,30 & 32.3\,/\,19\\
\midrule
UDP-style & GR00T, 8 & 0.0\,/\,92 & 0.5\,/\,0 & 0.5\,/\,0 & 12.8\,/\,67 & 10.2\,/\,70\\
 & GR00T, 12 & 8.9\,/\,75 & 24.3\,/\,0 & 24.3\,/\,0 & 22.0\,/\,56 & 13.1\,/\,83\\
 & $\pi_{0.5}$, 8 & 27.6\,/\,31 & 48.3\,/\,0 & 48.3\,/\,0 & 34.8\,/\,22 & 33.4\,/\,22\\
\midrule
TCP, half fast & GR00T, 8 & 0.0\,/\,99 & 0.2\,/\,0 & 0.2\,/\,0 & 7.6\,/\,65 & 0.6\,/\,93\\
 & GR00T, 12 & 0.8\,/\,77 & 4.6\,/\,0 & 12.5\,/\,0 & 21.1\,/\,25 & 16.5\,/\,42\\
 & $\pi_{0.5}$, 8 & 15.4\,/\,0 & 25.4\,/\,0 & 30.8\,/\,0 & 32.0\,/\,9 & 28.2\,/\,6\\
\bottomrule
\end{tabular}
\end{table*}

\subsection{Transport, restart behaviour, fleet composition and larger batches}\label{sec:sens}
Table~\ref{tab:robust} repeats the comparison with TCP restart after idle disabled, with UDP-style transport and with half-fast fleets. Disabling restart roughly halves the fixed-delay scheduler's starvation (GR00T, eight robots: 28.8\% to 14.7\%), so the transport's restart behaviour amplifies the effect of synchronised requests; the effect persists without it (14.7\% with restart disabled, 12.8\% with UDP-style transport, against 0.0\% for the proposed scheduler), and the ranking of schedulers is unchanged. The proposed scheduler is affected little by either change. Mixed execution horizons provide more opportunities to separate depletion times; in half-fast GR00T fleets, Lookahead starves more than EDF (12.5\% versus 4.6\% at twelve robots) under unit weights. The advantage is configuration-dependent: with 600\,KB observations in half-fast GR00T fleets, the TCP-style timer records slightly lower starvation than the proposed scheduler at eight and twelve robots (0.0\% and 4.6\% versus 1.0\% and 5.7\%).

Additional experiments raise the batch cap to 8 or 10 for fleets of 8--24 robots, with latencies beyond batch size five linearly extrapolated rather than measured. Under these assumed profiles, EDF and Lookahead have 73--99\% upload overlap while the proposed scheduler stays at 0--2\%, and the proposed scheduler has the lowest starvation in every configuration (e.g., sixteen GR00T robots with cap 8: 17.4\% against 25.3\% for EDF and Lookahead and 43.9\% for the fixed-delay scheduler). Larger batches lengthen inference beyond 133\,ms, so deliveries within that limit become rare for all schedulers at these sizes. These results test sensitivity under the extrapolation assumption only; they are kept separate from the measured-profile results.

\section{Related Work}
\paragraph{Shared inference for robot fleets.} Armory formulates batched robot serving around action-buffer evolution and proposes Lookahead scheduling~\cite{armory}. Kairos coordinates inference with robot execution~\cite{kairos}, ROSA supports shared serving of robotics foundation-model pipelines~\cite{rosa}, and Robion manages VLA stages and model placement under service-level objectives~\cite{robion}. MotionServe couples observation timing with slack-aware batch formation~\cite{motionserve}. Deadline- and slack-based selection of this kind has a long history in real-time scheduling~\cite{liu1973}. The present work studies the shared wireless uplink as an additional scheduling resource. Its comparisons evaluate EDF, a scheduler-level Lookahead and isolated fixed-delay assumptions in one simulator, rather than reproduce these complete systems.

\paragraph{Communication cost and asynchronous execution.} VLA-Perf analyses how model, hardware and deployment choices affect inference latency, including network cost~\cite{vlaperf}. CloudEdgeVLA addresses delayed cloud information through cloud--edge representation and policy design~\cite{cloudedgevla}, while ComVLA adapts the transmitted visual-token budget to channel capacity~\cite{comvla}. These approaches address different parts of the communication--inference pipeline and could be combined with fleet-level upload scheduling. Real-time chunking~\cite{rtc}, VLASH~\cite{vlash} and comparative studies of asynchronous inference~\cite{agouzoul} address the mismatch between delayed predictions and ongoing execution. Their focus is how to execute actions despite inference delay; the present scheduler instead reduces avoidable transfer and queueing delay before action delivery. Task-level evaluation is needed to determine how the two approaches interact.

\paragraph{Contention, synchronisation and freshness.} Bianchi's analysis provides the saturation reference for the contention model~\cite{bianchi}. Synchronisation among periodic senders has been studied in routing protocols~\cite{floyd}, and bus-bunching control provides an analogy for coordinated timing among repeated service cycles~\cite{bartholdi}; these precedents motivate treating correlated timing as a system property, without implying that the mechanisms are identical. Age of information formalises the timeliness of updates~\cite{aoi}. Here, we distinguish observation age at inference start, capture-to-arrival delay and execution age. The defer-and-promote principle of MFS~\cite{nuska} motivates delaying requests with ample slack so that urgent requests receive earlier service.

\section{Scope and Implementation Directions}
The evaluation establishes the scheduling--network interaction under controlled wireless and execution assumptions. It models stationary robots with good links, one spatial stream and a fixed PHY rate. Fading, rate adaptation, neighbouring networks and scheduled uplink OFDMA are outside the evaluated conditions. GPU service times use published L40S profiles, and larger-batch results rely on extrapolated latencies. The Bianchi comparison checks saturated contention behaviour; a burst-transfer measurement on a commodity access point is required to assess transfer-time accuracy under bursty TCP traffic, and the size of the effect depends on the transport's restart-after-idle setting. The simulation assumes synchronised clocks for capture commands, and slots are not protected against command-delay variation, payload variation, rate changes or a stale start-up slot estimate; sensitivity to the slot margin and guard interval has not yet been quantified.

The reported outcomes are action starvation, communication delay and action delivery under a stated delay criterion. They do not directly establish manipulation success, motion quality or safety. The influence of inference delay depends on the policy, task dynamics and asynchronous-execution method, and results for one model or task should not be transferred directly to another.

The scheduling rules define the next implementation stage: a server-side buffer monitor and batch planner will coordinate observation-capture commands over a Wi-Fi~6 access point and an edge GPU. The planned evaluation will begin with robot emulators replaying LIBERO observations, then extend to physical robots, and will log capture, upload start and completion, GPU start and completion, and chunk arrival, measuring capture-control timing, slot overruns, transfer latency and task success under heterogeneous links. MAC-level slot enforcement and slot durations that adapt to observed lateness are further directions for varying wireless conditions. The simulator, scheduler code, configuration files, seed list and result-processing scripts will be released with the paper.

\section{Conclusion}
GPU batching and wireless transfer timing are coupled in shared VLA serving. Robots served together can request their next observations together, producing upload bursts that delay inference even when average channel utilisation is low. In the evaluated configurations, coordinating slack-based robot selection, staggered uploads and model-dependent batch sizes removes this timing mismatch while delivering chunks soon after capture. The benefit depends on payload size, GPU latency, transport behaviour and the time available before buffer depletion. These findings provide a concrete basis for implementing joint upload and inference scheduling and evaluating its task-level effects on an edge-connected robot fleet.

\section*{Author Contributions and Use of AI Tools}
Y.~Aun led the study and, together with F.~Li and S.~Zhou, developed the research idea and its framing. Y.~Aun identified batch-induced upload synchronisation as the mechanism to investigate; defined the system model, workloads and benchmark choices; designed the scheduler and directed its iterations, including the slack-based selection, staggered capture slots and model-dependent batch sizing; specified the baselines, transport variants and evaluation criteria; validated the simulator outputs and results; and wrote and revised the manuscript. F.~Li and S.~Zhou contributed to the conception and framing of the work and to the critical review that shaped the revised evaluation, and reviewed the manuscript. S.-Y.~Liew advised on the networking aspects and on the experimental topology, and reviewed the manuscript.

AI-based assistants (Anthropic Claude) were used as research and writing aids under the authors' direction: to implement and run simulation code to the authors' specifications, to search and summarise related literature, and to help draft, edit and typeset text and figures. All code, numerical results, references and text were reviewed and validated by the authors, who take full responsibility for the content of this paper.

\end{document}